\documentclass[preprint,11pt,authoryear]{elsarticle}
\usepackage[T1]{fontenc}
\usepackage{lmodern}
\usepackage[margin=2.5cm]{geometry}
\usepackage{amsmath}
\usepackage{booktabs}
\usepackage{array}
\usepackage[skip=6pt]{caption}
\usepackage{microtype}
\usepackage[most]{tcolorbox}
\usepackage{pgfplots}\pgfplotsset{compat=1.18}\usepgfplotslibrary{groupplots,fillbetween}
\usepackage[hidelinks]{hyperref}
\newtcolorbox{answer}{colback=black!4,colframe=black!45,boxrule=0.4pt,arc=0pt,left=4pt,right=4pt,top=3pt,bottom=3pt,before skip=8pt,after skip=8pt}
\newcolumntype{L}[1]{>{\raggedright\arraybackslash}p{#1}}
\begin{document}

\begin{frontmatter}
\title{What Counts as One Fix? Shared Upgrade Work and What a Patching Budget Covers}
\author{Artur Zi\k{e}ba-Kozarzewski}
\affiliation{organization={KRYPTON Polska Sp.\ z o.o.},
            city={Warsaw},
            country={Poland}}

\begin{abstract}
Teams that cannot fix every known vulnerability use models to choose what to patch within a budget of working hours.
Several prioritization models, including recent ones, charge the effort to each vulnerability, whereas tools for dependency remediation count upgrades, one of which can close several vulnerabilities.
We conduct an exploratory sensitivity analysis of this choice on the vulnerabilities of 12 software systems, each confirmed for the installed version, with labour estimates from the literature.
A budget is measured by the share of the total priority score that it removes.
The result depends mainly on the marginal effort, the work that each additional vulnerability adds to an upgrade.
Without marginal effort, 40 hours of patching cover 59\% of the total priority; when each additional vulnerability costs as much as a full upgrade, they cover 12\%.
This holds with other priority scores, and the gap grows with the concentration of vulnerabilities in components.
The same assumption also changes how worthwhile it appears to disable vulnerable features until they are patched.
This effect is smaller and depends on two further conditions: whether the marginal effort is also charged to disabling, and whether the systems include applications that are vulnerable by design.
The realistic marginal effort remains unknown. Models should state what one fix is and how its cost grows,
and teams should record how long upgrades take together with the number of vulnerabilities they close.
\end{abstract}

\end{frontmatter}

\section{Introduction}\label{sec:intro}
Security teams rarely have enough staff time to fix every known vulnerability~\citep{shah2019selection}. They choose what to upgrade now, what to leave for later, and sometimes which features to disable until an upgrade is possible.
Decision models support this choice by assigning each action a benefit and a cost in working hours and searching for the optimal plan within a budget.

The output of such a model depends on what it counts as one fix. WebGoat, a training application in our testbed that is vulnerable by design, uses a library with 11 known vulnerabilities above our action threshold.
A model that charges 3 to 6 hours for each vulnerability asks for 33 to 66 hours of patching, although the team would upgrade the library once.
The team's work may still grow with the number of vulnerabilities, for example because each has to be assessed and checked after the upgrade, but we do not expect it to grow 11-fold.
If each vulnerability is charged separately and disabling the feature that uses the library is charged once, disabling looks like a large saving.
If the library upgrade is charged once, disabling saves a few hours at most and leaves the vulnerable code in place.

Both ways of counting appear in published models. Some charge the cost to each vulnerability~\citep{farris2018vulcon,shah2019selection}.
Recent examples are a survey whose main formulation charges effort to each vulnerability instance~\citep{jiang2026survey} and a framework that measures workload as the number of vulnerabilities that need urgent treatment~\citep{shimizu2026vmc}.
Others charge the cost to each patch or upgrade~\citep{serra2015pareto,omondi2026kevgraph}, or count upgrades~\citep{zhang2023coral}.
Prior work has noted that patches bundle fixes and that counting vulnerabilities may hide economies of scale~\citep{jacobs2020improving}.
Studies of configuration workarounds and of software debloating show that functionality can be disabled or removed to reduce exposure~\citep{huang2016talos,azad2019lessismore}.
Because the unit of cost is part of the definition of a model, its influence on the conclusion is easy to overlook.
A recent survey shows with a constructed example that changing the unit of effort can invert which ranking wins~\citep{jiang2026survey}. We measure how large this influence is on the data of one testbed.
We take 129 vulnerabilities in 12 software systems, confirm that each affects the installed version, and use labour estimates from the literature.
We then vary how the hours of a fix grow with the number of vulnerabilities it closes, from no marginal effort to full hours for each additional vulnerability.
Next we ask how the same assumption changes the value of disabling features when the hours could also be spent on patching.
The study is a sensitivity analysis on one testbed. It does not measure working time, survey the models in use, or test whether disabling features works in practice.

\subsection{Research Questions}\label{sec:intro-questions}
We ask two questions.
\begin{description}
\item[Q1 (patching).] How does the assumed cost of closing several vulnerabilities with one fix change what patching covers within a labour budget? (Section~\ref{sec:unit})
\item[Q2 (disabling features).] How does the same assumption change what disabling vulnerable features adds to patching, and on what else does this depend? (Section~\ref{sec:gate})
\end{description}

\subsection{Contributions}\label{sec:intro-contributions}
\begin{enumerate}
\item \textbf{A sensitivity analysis of what a patching budget covers,} over the whole range between cost per component and full hours per vulnerability, with checks against other priorities, systems and ways of planning (Section~\ref{sec:unit}).
\item \textbf{A worked example of the consequence for a second decision,} disabling vulnerable features. The example names the systems and assumptions on which the result rests and adds an explicit rule for features that themselves provide protection (Section~\ref{sec:gate}).
\end{enumerate}

\section{Background and Related Work}\label{sec:related}

Our questions draw on three groups of studies: models that choose what to remediate, mechanisms that disable functionality, and work on how sensitive security decisions are to assumptions. Section~\ref{sec:related-exposure} relates the first two to current practice, which also uses responses other than patching.

\subsection{Remediation Models and Their Unit of Cost}\label{sec:related-unit}
Table~\ref{tab:units} compares models that choose what to remediate or when, by the unit to which they charge cost.
We compiled the sample from targeted searches of arXiv, OpenAlex and the web, and from the references of the papers found. It documents which units are in use but does not estimate how common each is.

\subsubsection{Cost per Vulnerability}
VULCON~\citep{farris2018vulcon} selects vulnerabilities to mitigate within a monthly budget of personnel hours. The hours are attached to each vulnerability instance, that is, to each appearance of a vulnerability reported by the Nessus scanner on one host, port and protocol. The authors describe a scanner plugin as identifying the vulnerabilities it scans for. We infer that one finding may then cover several CVE identifiers that one update fixes; if so, the unit of VULCON lies between the two units we compare.
\citet{shah2019selection} use the same kind of model, and \citet{hore2023deepvulman} add a learned decision on how many resources to spend in each period.
\citet{zhang2020scheduling}, \citet{goohs2022reducing} and \citet{jiang2025replay} study other questions, such as patch ordering or attacker responses, but they also attach the cost or the budget to the individual vulnerability.
This is reasonable when each vulnerability needs its own work and overstates the work when one upgrade closes several vulnerabilities.

\subsubsection{Cost per Patch or Upgrade}
\citet{serra2015pareto} charge cost to the patch and state that one patch may fix several vulnerabilities. KEVGraph~\citep{omondi2026kevgraph} looks for the smallest set of upgrades that removes the vulnerabilities of a project.
\citet{dey2015policies} model a fixed cost for each patching operation, which makes it attractive to patch in batches.
The name of the cost alone does not distinguish the units. \citet{cavusoglu2008patch} speak of a cost per patch, but in their model each patch corresponds to one vulnerability; only the fixed cost of an update is shared.

\subsubsection{The Gap Between the Units}
The difference between the units has been noticed before. \citet{jacobs2020improving} measure effort by the number of vulnerabilities and add that vendors often bundle many fixes into one patch, so that their results may underestimate economies of scale.
\citet{pashchenko2022vuln4real} show that counts of vulnerable dependencies are inflated, for example by dependencies used only during development.
They count the dependencies that are actually vulnerable, so that development and audit resources can be allocated correctly.
The authors of VULCON ask, as future work, whether time could be saved by fixing correlated vulnerabilities together.
Tools for dependency remediation already treat the upgrade as the unit of work. The VulnBump benchmark groups the findings of the Snyk scanner into fix groups. Each group is one upgrade or pin together with the vulnerabilities it fixes~\citep{pasiunaite2026vulnbump}.
KEVGraph selects the smallest set of upgrades~\citep{omondi2026kevgraph}.
Data on the size of the bundles exist as well: \citet{frei2010portfolios} report that on private users' computers a portfolio of 89 products leads on average to 79 patch actions and 321 vulnerabilities per year.
The number of vulnerabilities per dependency has also been measured. In GitHub projects, a vulnerable direct npm dependency carries on average 2.60 vulnerabilities, a RubyGems dependency 2.27 and an indirect npm dependency 5.16~\citep{zerouali2022npm}.
We do not claim to have discovered the difference between the units. We measure its effect on the coverage of a patching budget and on the decision whether disabling features is worth its hours, with the same vulnerabilities and the same budget.

In the sample of Table~\ref{tab:units} we found no model that charges cost per vulnerability and also offers disabling application features as an alternative to patching.
\citet{jiang2026survey} extend their formulation to several actions for each vulnerability instance, each with its own effort and efficacy, and note that isolation can partially mitigate exposure while a patch awaits a restart. This is a partial mitigation of one vulnerability instance, not the disabling of an application feature that may reach several vulnerabilities.
The model of \citet{serra2015pareto} has both patches and deactivation, but charges cost per patch.
What we say about disabling features is a warning for models that would combine the two, not a correction of a published result.

\begin{table}[t]
\centering\small
\caption{Unit to which selected models charge the cost of remediation. Purposive sample; the table does not survey the field.}\label{tab:units}
\begin{tabular}{@{}L{5.2cm}L{3.6cm}L{5.6cm}@{}}
\toprule
Model & Unit of cost & What is chosen \\
\midrule
\citet{farris2018vulcon}; \citet{shah2019selection} & vulnerability instance & vulnerabilities to mitigate in a monthly hour budget \\
\citet{hore2023deepvulman} & vulnerability instance & vulnerabilities, with learned resource allocation \\
\citet{zhang2020scheduling} & vulnerability, one patch each & patching schedule of operators \\
\citet{goohs2022reducing} & vulnerability, with fixed cost & patch plan against an adversary \\
\citet{jiang2025replay} & vulnerability--host instance & patching rule under a budget \\
\citet{jiang2026survey} & vulnerability instance; shared setup per restart batch in an extension & remediation portfolio under effort, downtime and deadlines \\
\citet{shimizu2026vmc} & number of vulnerabilities (workload) & vulnerabilities to treat urgently \\
\midrule
\citet{serra2015pareto} & patch & products to deactivate and patches to apply \\
\citet{omondi2026kevgraph} & upgrade & smallest set of upgrades \\
\citet{zhang2023coral} & upgrade (number of major upgrades, secondary objective) & compatible dependency versions that fix vulnerabilities \\
\citet{caulfield2015optimizing} & network node & time spent monitoring, patching and recovering \\
\citet{dey2015policies} & patching operation & when to patch \\
\citet{cavusoglu2008patch} & patch plus operation & when to patch; one patch per vulnerability \\
\bottomrule
\end{tabular}
\end{table}

\subsection{Exposure Management and Mitigation Without Patching}\label{sec:related-exposure}
Practitioners describe vulnerability management as part of continuous threat exposure management (CTEM).
An industry web page attributes the concept to Gartner and describes it as a five-step process of scoping, discovery, prioritization, validation and mobilization~\citep{ibm2026ctem}.
According to the same page, in the mobilization step security teams recommend specific remediations for each vulnerability, including new controls, specific patch versions and configuration changes.
We use the term only to name this practice.
Research on prioritization covers related signals. A recent survey examines how prioritization methods assess technical impact and present exploitability, account for deployment context and code reachability, forecast future exploitation, and aggregate risk across interdependent assets~\citep{jiang2026survey}.
Our score uses some of these signals, namely EPSS, KEV and a reachability factor, but no signal of network exposure (Section~\ref{sec:instrument}).

Recent work differs in the unit of cost. The main formulation of the survey charges effort to each vulnerability instance.
An extension charges shared setup and downtime once per restart batch, and the survey notes that one shared-library update can fix several flaws at once~\citep{jiang2026survey}.
Vulnerability Management Chaining measures workload as the number of vulnerabilities that need urgent treatment~\citep{shimizu2026vmc}.
SSVC takes as the unit of work a remediation or a mitigation applied to a product version instance and notes that both often address multiple vulnerabilities. It also states that there is not necessarily a reliable way to aggregate a recommendation from the constituent vulnerabilities, and its examples treat a remediation as the patch of one vulnerability~\citep{spring2021ssvc}.
Tools for dependency remediation count upgrades; CORAL, for example, minimizes the risk of vulnerabilities with the number of major upgrades as a secondary objective~\citep{zhang2023coral}.

Patching is one of several responses to a vulnerability. Besides patching, the NIST guide lists disabling a vulnerable feature and isolating vulnerable assets with firewalls and network segmentation~\citep{souppaya2022nist}.
SSVC lists configuration changes and firewall rules among mitigations that limit a system's exposure~\citep{spring2021ssvc}.
In interviews at Dutch municipalities, all respondents reported generic measures such as firewalls, address translation (NAT) and network segmentation, but only one case had a mitigation specific to an observed vulnerable system~\citep{ethembabaoglu2024unpatchables}.
Disabling features, the subject of Q2 and of the next subsection, is one such response. Network controls are not part of our model (Section~\ref{sec:threats-external}).

\subsection{Disabling Features as Mitigation}\label{sec:related-disable}
Disabling functionality is an established way to reduce exposure, and combining it with patching is not new.
In the model of \citet{serra2015pareto} the defender may both deactivate products and apply patches, and looks for a good balance between security and productivity.
In their model, deactivation costs productivity and applies to whole products. In ours, it costs working hours and applies to individual features of an application.

Other studies show what can be disabled. \citet{huang2016talos} find that existing configuration options offer a workaround for 25.2\% of the vulnerabilities they examined in six applications, so configuration-based disabling is unavailable for most of them.
Many of these workarounds disable a whole module, including functions that are not vulnerable, and one of them disables authentication. Our rule for protective features is meant to prevent side effects of this kind.
\citet{koo2019configuration} remove libraries that are needed only by configuration options that are not in use, and \citet{azad2019lessismore} remove code of web applications that their users do not exercise.
NodeShield~\citep{cornelissen2025nodeshield} keeps the code but restricts, at run time, what each component listed in a software bill of materials (SBOM) may access.

These mechanisms act on what an application does not need or on what a component should not do. The mechanism we study starts from a specific vulnerability with a high priority and asks whether the affected feature is dispensable for a limited time.
Because the studies measure different quantities, such as removed code, blocked attacks or vulnerabilities with a workaround, we do not compare their figures with ours.

\subsection{Sensitivity of Security Decision Models}\label{sec:related-sensitivity}
Whether a measure appears worthwhile depends on the assumptions of the model. \citet{iannacone2020quantifiable} survey cost--benefit models for cyber defence and report that they found no use of sensitivity analysis to identify the most critical assumptions.
Their survey does not cover remediation models in particular. We add one numerical case, in which the assumption is how the cost of a fix grows with the number of vulnerabilities it closes.

The structure of costs has been studied for security controls. \citet{albanese2012hardening} argue that hardening actions should not be treated as independent, since patching many systems may cost nearly as much as patching one, and they define a cost for combinations of actions.
Our case is the same effect at a different level, where several vulnerabilities share one upgrade. The form we use, a fixed cost plus a cost for each additional item, is also common; \citet{cavusoglu2008patch} use it for updates that contain several patches.
\citet{fielder2016decision} take the opposite approach. They set the direct cost of a control to the sum of the repair costs of all vulnerabilities it covers, so that a control that covers more appears more expensive.
\citet{uuganbayar2021optimisation} study how to choose controls when their effects on several threats combine; we return to their results in Section~\ref{sec:unit-solver}.

\section{Study Design}\label{sec:design}

We take one list of vulnerabilities, one labour budget and one set of hour estimates, and change what counts as one fix and how its hours grow.
A vulnerability patch and a component upgrade receive the same range of hours, and an image upgrade receives the longer range for a system upgrade.
Both questions use the same systems.

\subsection{Terms}\label{sec:terms}
\begin{description}
\item[Match.] A pair of a published vulnerability and a software component in which it is reported. We count matches, so one vulnerability present in two components counts twice.
For readability we write \emph{vulnerability} for a match below.
\item[Priority.] A score from 0 to 10 that our prioritization pipeline assigns to a match (Section~\ref{sec:instrument}).
\item[Actionable.] A match whose priority leads to the decision \emph{act} or \emph{attend}, the two most urgent of four levels. We take the names of the levels (\emph{track}, \emph{track*}, \emph{attend}, \emph{act}) from the CISA guide to the SSVC decision scheme~\citep{cisa2022ssvc,spring2021ssvc}; \emph{track*} denotes closer monitoring than \emph{track}. The thresholds that assign these levels are our own.
\item[Version-confirmed.] A match for which the OSV database~\citep{osv2026} lists the exact installed version as affected.
\item[Component.] A package name in the SBOM of one system. Several versions or packages with the same name count as one component.
\item[Fix.] The unit of work to which hours are charged: the patch of one vulnerability, the upgrade of one component, or the upgrade of one container image or application (\emph{image} for short).
\item[Deactivation.] The action of disabling a feature of an application until its vulnerable component is patched. We use \emph{disabling features} for the mechanism and \emph{deactivation} for the action in the decision model.
\item[Coverage.] The share of the total priority, that is, of the sum of the priority scores of the actionable vulnerabilities, that a plan removes.
\item[Marginal effort.] The share $a$ of the hours of an upgrade that each additional vulnerability closed by the upgrade adds (Section~\ref{sec:model-shared}).
\item[Benefit of deactivation.] The coverage of the optimal plan that may use deactivation, minus the coverage of the optimal plan that may only patch.
We give it in percentage points and, in relative terms, as a percentage of the coverage of patching alone.
\end{description}

\subsection{Testbed and Version Check}\label{sec:testbed}
The testbed consists of 18 SBOMs, that is, machine-readable lists of the components of a system.
Of these, 12 describe public container images and applications, 4 describe applications that are vulnerable by design for security training
(DVWA, WebGoat, OWASP Juice Shop and a Log4Shell demonstration), and 2 describe in-house applications.
We chose the systems on purpose to cover different ecosystems and sizes; they are not a random sample.
The same testbed is described in a companion study of dependency graphs in SBOMs~\citep{zieba2026topology}.

Vulnerability data were frozen on 3 July 2026, and all results rest on that snapshot.
Matching by package name can attach a vulnerability to a version that it does not affect. We therefore checked every match against OSV with the exact package version, on 31 October 2026.
Of the 251 actionable matches, 129 are confirmed, 72 are refuted, and 50 cannot be resolved.

The main population is the 129 confirmed matches, with 116 distinct CVE identifiers. They concern 43 components in 12 of the 18 systems; the other systems have no confirmed actionable match.
We repeat the analysis on the 179 matches that are not refuted and on all 251. We treat these two populations as variants; neither bounds the result.
Because 3 of these 12 systems are vulnerable by design, we also report the results without them, on 76 matches.

\subsection{The Pipeline as an Instrument}\label{sec:instrument}
The priority comes from our own pipeline. We use the pipeline as an instrument and do not claim that it ranks better than others.
It starts from a weighted sum of the severity (the CVSS score), the estimated probability of exploitation (the EPSS score)~\citep{jacobs2023enhancing} and the importance of the component in the dependency graph.
The weights depend on the package ecosystem. The sum is multiplied by a reachability factor: 1 if the component is known to be used, one half if this is uncertain, and 0 if there is evidence that it is not used.
A missing CVSS score is replaced by a medium score (5.0), and a missing EPSS score by zero.
The EPSS scores of the snapshot come from version 5 of the EPSS model, in use since 15 June 2026~\citep{empirical2026epssv5}.
If the dependency graph gives no importance value, the pipeline uses a default of 0.5, which exceeds every measured value (maximum 0.26). This affects 12 of the 129 main vulnerabilities; Section~\ref{sec:unit-robust} examines the effect of this choice.
For a vulnerability listed in the CISA catalogue of known exploited vulnerabilities (KEV)~\citep{cisa2021kev}, uncertain use does not lower the score. The score is raised if the vulnerability is listed in KEV, if threat groups relevant to the organization are linked to it, or if exploit code is known.
The result is capped at 10.

Thresholds turn the score into a decision, and they depend on how critical the system is for its organization.
For systems labelled \emph{essential}, a match is actionable from 3.5 and reaches \emph{act} from 6.0; for systems labelled \emph{important}, from 4.5 and 7.0.
The organization profiles that carry these labels are ours (Section~\ref{sec:model-assumptions}).

The comparison of units does not require the score to be a correct measure of risk, because every unit uses the same scores.
The size of the difference, however, depends on how the scores are spread over components.
We therefore repeat the main analysis with three other weights: equal weights, the CVSS score alone and the EPSS score alone.

\subsection{Feature Maps and the Protective-Feature Rule}\label{sec:maps}
A \emph{feature map} lists the features of one system, the components that each feature uses, its entry points (for example URL paths) and its criticality.
We wrote one map for each system. Together the 18 maps contain 150 features at five levels of criticality, counted after the rule described below:
21 mission-critical, 55 business-critical, 33 operational, 21 convenience and 20 experimental.

A policy decides which features may be disabled without asking an operator.
If a vulnerable component has the decision \emph{act}, its operational, convenience and experimental features may be deactivated automatically; for \emph{attend}, only convenience and experimental ones; and for \emph{track*}, only experimental ones. The decision model considers only actionable vulnerabilities, so deactivations under \emph{track*} do not enter it.
Business-critical features require approval, and mission-critical features are never deactivated. In the decision model of Section~\ref{sec:model} only automatic deactivation is available.

Some features protect the system themselves, and disabling them could increase risk.
For this reason we require approval for every feature that provides logging or monitoring, authentication, encryption, input checking or the delivery of updates.
The five classes refer to controls in the NIST catalogue~\citep{nist2020controls}; the decision to require approval is ours.
We applied the rule to features whose main purpose is one of these functions, and we count package management as the delivery of updates.
The 2 features that touch these functions only partly, an administrative page that shows logs and a monitoring dashboard, remain automatic.
Requiring approval for them as well changes the benefit of deactivation by at most 0.3 percentage points, which is within the variation between separately drawn variants (Section~\ref{sec:model-solution}).
The rule can only reduce the number of automatic deactivations. We introduced it after a first run of the decision model, in which logging had been disabled, and then recomputed all results; Section~\ref{sec:gate-policy} gives the effect.

\subsection{Decision Model}\label{sec:model}

\subsubsection{Actions and Hours}\label{sec:model-hours}
A plan is a set of fixes and deactivations whose total labour fits the budget. The hours come from \citet{farris2018vulcon}, who interviewed the security engineers of one operations centre.
The engineers estimated 3 to 6 hours for a vulnerability that requires a version upgrade and 6 to 9 hours for a system upgrade.
For items such as weak ciphers, default passwords, configuration changes and password updates, they estimated 1 to 3 hours.
These figures are expert estimates.

We apply them as follows: a vulnerability patch or a component upgrade takes 3--6 hours, an image upgrade 6--9 hours, and a deactivation 1--3 hours.
In the source, hours are attached to each scanner finding on each host, port and protocol; we attach them to each version-confirmed match of a CVE and a component. Attaching the same hours to a component or an image is the change whose effect we study.

The main budget is 40 hours, which the same source gives as the approximate monthly effort of the whole organization. We vary it up to 160 hours, as the source does.
One budget serves all systems together.

\subsubsection{Assumptions}\label{sec:model-assumptions}
We make the following assumptions.
\begin{itemize}
\item Deactivation is treated as a configuration change, and the upgrade of a container image as a system upgrade.
\item A deactivation removes at most a share $\eta=0.9$ of the priority of a vulnerability (Section~\ref{sec:model-objective}).
\item The marginal effort is linear and the same for every component (Section~\ref{sec:model-shared}).
\item Each system has one deployment, and the organization profiles and criticality labels were written by us.
\end{itemize}
Sections~\ref{sec:unit-robust} and~\ref{sec:unit-sensitivity} test how sensitive the results are to these assumptions.

\subsubsection{Objective}\label{sec:model-objective}
Let $V$ be the set of actionable vulnerabilities and $w_v$ the priority of vulnerability $v$. Each $v$ is closed by exactly one fix $p(v)$.
Let $x_p=1$ if fix $p$ is carried out, let $Y$ be the set of deactivation actions carried out, and let $\eta$ be the effectiveness of deactivation, defined below. The optimal plan solves
\begin{equation}\label{eq:objective}
\max_{x,\,Y}\ \sum_{v\in V} w_v\,\max\bigl(x_{p(v)},\ \eta\, s_v(Y)\bigr)
\quad\text{subject to}\quad \sum_{p} h_p x_p+\sum_{d\in Y} h_d\le B ,
\end{equation}
where $h_p$ and $h_d$ are hours, $B$ is the budget and $s_v(Y)$ is the share of the entry points of the affected features that $Y$ closes.
If a map gives no entry points for these features, $s_v(Y)$ is the share of the affected features themselves.
A deactivation action disables one feature, except in the first variant below, where it disables the permitted features for one vulnerability.

A patch removes the whole priority of the vulnerabilities it closes. Deactivation removes at most a share $\eta=0.9$ of it, because a disabled feature leaves the vulnerable code in place.
The two effects do not add up: once a vulnerability is patched, deactivation brings nothing more for it.

\subsubsection{Three Units}\label{sec:model-units}
The three variants differ in $p(v)$, in the hours of a fix and in how deactivation is charged.
\begin{description}
\item[Vulnerability.] Every vulnerability has its own fix. Deactivation is also charged separately for each vulnerability, because the source attaches hours to vulnerabilities whatever the type of work.
\item[Component.] All vulnerabilities of one component in one system share one fix. Deactivation is charged once per feature.
\item[Image.] All vulnerabilities of one system share one fix, with the higher hours of a system upgrade. Deactivation is charged once per feature.
\end{description}
The first variant differs from the others in the unit of both actions. To separate the two changes, we also compute a mixed variant with
patches per vulnerability and deactivation once per feature. Table~\ref{tab:unit} lists all variants.

\subsubsection{Marginal Effort}\label{sec:model-shared}
The units above are extreme cases. In practice an upgrade that closes many vulnerabilities may take longer than one that closes a single vulnerability, though less than proportionally longer.
For the component unit we let the hours of an upgrade grow with the number $n_p$ of vulnerabilities it closes:
\begin{equation}\label{eq:shared}
h_p = h\,\bigl(1+a\,(n_p-1)\bigr),\qquad 0\le a\le 1 .
\end{equation}
Here $h$ is drawn from 3--6 hours, $a$ is the marginal effort, and $n_p$ counts the actionable vulnerabilities of the component, that is, those the team has to deal with.
The 43 components hold 872 version-confirmed vulnerabilities in total, most of them below the actionable level, and an upgrade closes all of them; Section~\ref{sec:unit-robust} also charges the marginal effort for all of them.
With $a=0$ all work is shared, which is the component unit, and with $a=1$ every vulnerability costs full hours.
A marginal effort of $a=0.1$ means 18 to 36 minutes for each additional vulnerability.
The case $a=1$ is close to the mixed variant but not equal to it. The upgrade is still carried out as a whole, so a plan cannot pick only the most urgent or the cheapest patches of a component.
Because we have no data on $a$, we show the whole range and do not recommend a value.

\subsubsection{Solution and Uncertainty}\label{sec:model-solution}
We compute the optimum exactly, with hours rounded to a grid of 0.05 hours. Actions that share no vulnerability are independent, so we enumerate all combinations within each group of linked actions and combine the groups by dynamic programming over the budget.
Hours are uncertain, so we draw them 300 times, separately and uniformly for each action, and report the median with the 5th and 95th percentiles. Relative figures are medians of the per-draw ratios.
In each draw, the plans with and without deactivation use the same hours for the same fix.
Draws are paired within a variant. Different variants, such as those without one system or with other rules, use different draws, so differences of a few tenths of a point between them are not interpretable.
The optimal plan is computed for each draw, as if the hours were known in advance. We also compute what patching covers if the order is fixed on mid-range hours, by priority per hour, and carried out until the next upgrade no longer fits (Section~\ref{sec:unit-robust}).
The percentiles reflect only the uncertainty in the hour estimates.

\subsubsection{Model Limitations}\label{sec:model-limits}
The model assumes that a fixed version exists for every vulnerability and that the upgrade succeeds.
It has no cost for failed upgrades, for downtime or for the functionality that users lose; \citet{serra2015pareto}, in contrast, treat lost productivity as a separate objective.
It does not charge the hours needed to enable a feature again, although the patch is still due.
The benefit of deactivation is thus a benefit within one budget period, and the patching work remains to be done later.
The omitted costs act in both directions: lost functionality and later reactivation would lower the benefit, while failed upgrades and downtime caused by patching would raise it.

\subsection{Order of Analyses}\label{sec:order}
This is an exploratory study, and we make no confirmatory claim.
The units, actions, hours, budgets and number of draws in Section~\ref{sec:model} were written down before this model was run, but after we had seen the results of an earlier model with other costs.
The protective-feature rule was fixed next, and all results were recomputed under it.
Benefits in percentage points and the mixed variant were added after the main results were known.
The remaining analyses were added last, after internal reviews of complete drafts. They are the marginal effort (Equation~\ref{eq:shared}), the variation of $\eta$, the leave-one-system-out runs, the other weights, the plan fixed in advance and the comparison with a greedy heuristic.
After a second independent review, we corrected one feature map, which had linked a DVWA lesson to the source package of the Apache server and so to all of its vulnerabilities. We also extended the protective-feature rule to package management and recomputed all results.
Before this model was run, we had also found and repaired a defect in the matching of component names between SBOMs and feature maps; all figures here come from the repaired version.

\section{Coverage of a Patching Budget (Q1)}\label{sec:unit}

\begin{table}[t]
\centering\small
\caption{Variants of the cost model and their results at 40 hours on 129 confirmed vulnerabilities. Median [5th, 95th percentile] of 300 draws; $a$ is the marginal effort (Equation~\ref{eq:shared}). The second row comes from separate draws, so patching alone differs slightly from the first.}\label{tab:unit}
\begin{tabular}{@{}llll@{}}
\toprule
Hours of patching & Hours of deactivation & \shortstack[l]{Covered by\\patching alone (\%)} & \shortstack[l]{Added by deactivation\\(percentage points)} \\
\midrule
Per vulnerability & per vulnerability & 14.2 [13.2, 15.2] & 3.1 [2.0, 4.2] \\
Per vulnerability & once per feature & 14.2 [13.0, 15.2] & 9.0 [8.3, 9.6] \\
\addlinespace
Per component, $a=0$ & once per feature & 58.6 [55.1, 62.4] & 1.3 [0.0, 2.7] \\
Per component, $a=0.1$ & once per feature & 41.2 [37.4, 45.5] & 4.4 [1.6, 6.8] \\
Per component, $a=0.25$ & once per feature & 27.2 [23.2, 31.8] & 7.6 [4.2, 9.2] \\
Per component, $a=1$ & once per feature & 11.9 [10.3, 13.4] & 9.4 [8.7, 10.0] \\
\addlinespace
Per image & once per feature & 89.8 [81.2, 89.8] & 0.6 [0.0, 5.2] \\
\bottomrule
\end{tabular}
\end{table}

\subsection{The Two Units}\label{sec:unit-patching}
The same 40 hours cover 14.2\% of the total priority when each vulnerability is charged separately and 58.6\% when the fix is a component upgrade (Table~\ref{tab:unit}).
The gap holds on all three populations and at larger budgets (Table~\ref{tab:budget}).

Part of this gap is arithmetic. At mid-range hours the budget pays for 8 fixes.
If all vulnerabilities had the same priority and were spread evenly over the 43 components, 8 fixes would cover 6\% of the total priority when each closes one vulnerability, and 19\% when each upgrades a component.
The rest comes from the data, because vulnerabilities are concentrated: one component has 17 of them, while 23 components have only one each.
The 8 components with the highest total priority hold 55\% of it; the 8 vulnerabilities with the highest priority hold 12\%.
The size of the gap depends on this concentration, and there would be no gap if every component had a single vulnerability.

\begin{table}[t]
\centering\small
\caption{Coverage by patching alone and benefit of deactivation, by population and budget. Medians of 300 draws.}\label{tab:budget}
\begin{tabular}{@{}lrrrrrrr@{}}
\toprule
& & \multicolumn{3}{c}{Covered by patching alone (\%)} & \multicolumn{3}{c}{Benefit (percentage points)} \\
\cmidrule(lr){3-5}\cmidrule(l){6-8}
Population & Hours & Vulnerability & Component & Image & Vulnerability & Component & Image \\
\midrule
confirmed (129) & 40 & 14 & 59 & 90 & 3.1 & 1.3 & 0.6 \\
 & 80 & 25 & 82 & 99 & 4.0 & 0.6 & 0.6 \\
 & 160 & 43 & 96 & 100 & 4.4 & 0.4 & 0.0 \\
\addlinespace
not refuted (179) & 40 & 10 & 64 & 86 & 1.9 & 1.0 & 2.6 \\
 & 80 & 19 & 82 & 99 & 2.5 & 0.4 & 0.5 \\
 & 160 & 33 & 95 & 100 & 2.9 & 0.4 & 0.0 \\
\addlinespace
all matches (251) & 40 & 8 & 58 & 78 & 1.9 & 2.0 & 4.7 \\
 & 80 & 14 & 75 & 95 & 2.5 & 1.1 & 0.0 \\
 & 160 & 25 & 88 & 100 & 3.0 & 0.8 & 0.0 \\
\bottomrule
\end{tabular}
\end{table}

\subsection{Between the Two Units}\label{sec:unit-shared}
\begin{figure}[t]
\centering
\tikzset{glowna/.style={black,thick,mark=*,mark size=1.3pt},bezcel/.style={black!60,thick,dashed,mark=square*,mark size=1.2pt,mark options={solid}},
  wszyst/.style={black!35,thick,mark=triangle*,mark size=1.6pt},bezwg/.style={black!60,thick,dotted,mark=o,mark size=1.4pt,mark options={solid}}}%
\begin{tikzpicture}
\begin{groupplot}[group style={group size=2 by 1,horizontal sep=1.7cm},width=0.47\textwidth,height=5.6cm,
  xlabel={Marginal effort $a$},xmin=0,xmax=1,ymin=0,label style={font=\small},tick label style={font=\small},grid=major,grid style={black!12}]
\nextgroupplot[ylabel={Covered by patching (\%)},ymax=75,legend to name=curvelegend,legend columns=2,legend cell align=left,legend style={font=\small,draw=none,/tikz/every even column/.append style={column sep=0.6cm}}]
\addplot[draw=none,name path=lo,forget plot] table[x expr=\thisrow{a}/100,y=base_lo]{curve.dat}; \addplot[draw=none,name path=hi,forget plot] table[x expr=\thisrow{a}/100,y=base_hi]{curve.dat};
\addplot[black!15,forget plot] fill between[of=lo and hi];
\addplot[glowna] table[x expr=\thisrow{a}/100,y=base]{curve.dat}; \addplot[bezcel] table[x expr=\thisrow{a}/100,y=base_nondemo]{curve.dat}; \addplot[wszyst] table[x expr=\thisrow{a}/100,y=base_all]{curve.dat}; \addplot[bezwg] table[x expr=\thisrow{a}/100,y=base_nowebgoat]{curve.dat};
\addlegendimage{black,thick,densely dashdotted,mark=diamond*,mark size=1.6pt,mark options={solid}}
\legend{confirmed,{without vulnerable-by-design applications},all matches,{without WebGoat},{marginal effort also for deactivation}}
\nextgroupplot[ylabel={Benefit of deactivation (points)},ymax=15]
\addplot[draw=none,name path=lo,forget plot] table[x expr=\thisrow{a}/100,y=pp_lo]{curve.dat}; \addplot[draw=none,name path=hi,forget plot] table[x expr=\thisrow{a}/100,y=pp_hi]{curve.dat};
\addplot[black!15,forget plot] fill between[of=lo and hi];
\addplot[glowna] table[x expr=\thisrow{a}/100,y=pp]{curve.dat}; \addplot[bezcel] table[x expr=\thisrow{a}/100,y=pp_nondemo]{curve.dat}; \addplot[wszyst] table[x expr=\thisrow{a}/100,y=pp_all]{curve.dat}; \addplot[bezwg] table[x expr=\thisrow{a}/100,y=pp_nowebgoat]{curve.dat};
\addplot[black,thick,densely dashdotted,mark=diamond*,mark size=1.6pt,mark options={solid}] table[x expr=\thisrow{a}/100,y=pp_sym]{curve.dat};
\end{groupplot}
\end{tikzpicture}

\pgfplotslegendfromname{curvelegend}
\caption{Coverage by patching alone (left) and benefit of deactivation (right) at 40 hours, depending on the marginal effort $a$. Medians of 300 draws; the shaded area is the range between the 5th and 95th percentiles for the confirmed matches. Except for all matches, the curves use the confirmed matches; the dash-dotted curve, shown in the right panel only, also charges the marginal effort to deactivation (Section~\ref{sec:unit-disabling}).}\label{fig:curve}
\end{figure}
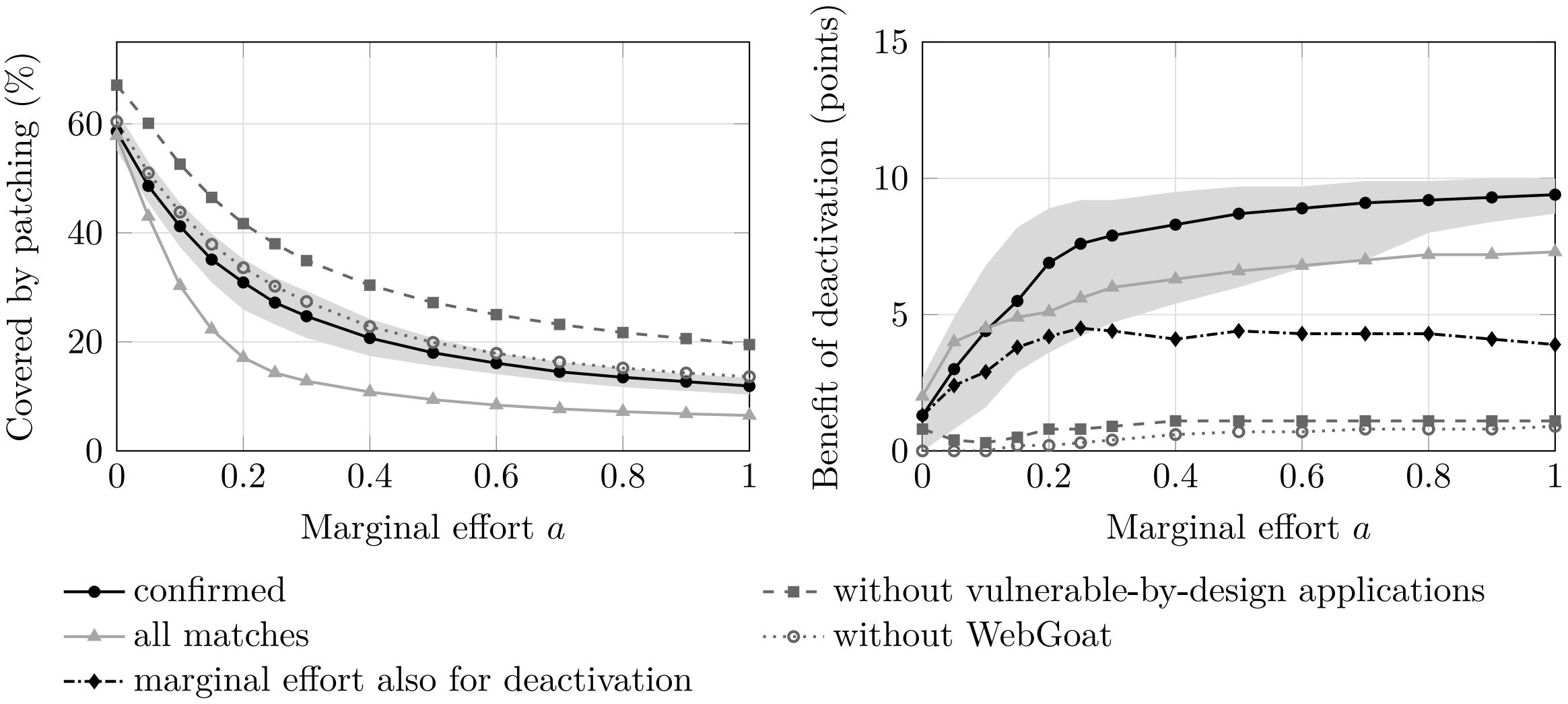

The two units assume that additional vulnerabilities add either no work or full work to an upgrade, and Figure~\ref{fig:curve} (left) shows the values in between.
A small marginal effort already changes the result. At $a=0.1$, 40 hours cover 41\% of the total priority instead of 59\%; they cover 27\% at $a=0.25$ and 12\% at $a=1$.

The curve is steepest at the left end. The components with the most vulnerabilities also hold much of the priority, and their upgrades become expensive as soon as each vulnerability adds some work.
A model that uses cost per component rests on an assumption as strong as one that uses cost per vulnerability, namely that $a$ is close to zero.

\subsection{Robustness}\label{sec:unit-robust}
Table~\ref{tab:robust} repeats the analysis under other assumptions. In every row, coverage at $a=1$ is less than one third of coverage at $a=0$.

\begin{table}[t]
\centering\small
\caption{Coverage by patching alone (\%) at 40 hours under other assumptions. Medians of 300 draws.}\label{tab:robust}
\begin{tabular}{@{}lrrrrr@{}}
\toprule
& & \multicolumn{4}{c}{Per component, marginal effort $a$} \\
\cmidrule(l){3-6}
& \shortstack[r]{Per\\vulnerability} & 0 & 0.1 & 0.25 & 1 \\
\midrule
Main result & 14 & 59 & 41 & 27 & 12 \\
\addlinespace
Weights: all vulnerabilities equal & 9 & 57 & 38 & 24 & 9 \\
Weights: severity (CVSS) only & 11 & 56 & 37 & 24 & 10 \\
Weights: exploitation probability (EPSS) only & 19 & 73 & 56 & 38 & 18 \\
\addlinespace
Plan fixed before the hours are known & 12 & 55 & 35 & 21 & 9 \\
$n_p$ counts all confirmed vulnerabilities & 14 & 59 & 30 & 18 & 7 \\
\addlinespace
Without WebGoat & 16 & 60 & 44 & 30 & 14 \\
Without all applications vulnerable by design & 21 & 67 & 53 & 38 & 20 \\
Matches that are not refuted (179) & 10 & 64 & 39 & 20 & 8 \\
All matches (251) & 8 & 58 & 30 & 14 & 6 \\
\bottomrule
\end{tabular}
\end{table}

Our priority score is not validated, so we replaced it on the same list. With equal weights, severity alone or the probability of exploitation alone, coverage falls from 56--73\% at $a=0$ to 9--18\% at $a=1$.
The conclusion is not an artefact of our scoring, although the list of vulnerabilities still depends on it, because our thresholds select it.
The default for unknown component importance matters little as well: with the median of the known values instead, 124 vulnerabilities remain actionable, and patching covers 14.6\% per vulnerability and 59.7\% per component.

The optimal plan for known hours is optimistic, because it can prefer upgrades that turn out to be cheap. If the order is fixed in advance, coverage is lower throughout but falls in the same way, from 55\% to 9\%. This order stops at the first upgrade that does not fit, so the drop combines the value of knowing the hours with a simple stopping rule.

The definition of $n_p$ matters more. If the marginal effort is charged for all 872 confirmed vulnerabilities of the components instead of the 129 actionable ones, coverage falls faster: to 30\% at $a=0.1$, 18\% at $a=0.25$ and 7\% at $a=1$ (Table~\ref{tab:robust}). Our main figures use the more cautious definition.

Leaving out any one of the 12 systems gives a coverage of 14--19\% per vulnerability and 59--75\% per component at $a=0$.

Finally, the model lets every vulnerability be patched. In our query to OSV on 27 December 2026, however, 4 of the 129 had no fixed version for the package, and OSV no longer listed another 3 for the package at all. If no upgrade closes these 7, patching per component covers 57.5\% instead of 58.6\%.

\subsection{How the Gap Depends on Concentration}\label{sec:unit-concentration}
How large the gap is elsewhere depends on how vulnerabilities are spread over components. To show this, we kept the 129 priorities and 43 components of the main population and spread the vulnerabilities over the components synthetically.
Every component received at least one vulnerability, and the others were assigned with probabilities proportional to $k^{-s}$, where $k$ is the rank of the component and $s$ runs from 0 to 2.5.
Priorities were assigned at random, so that large components are not more urgent than small ones. We measure concentration by the Gini coefficient of the number of vulnerabilities per component and use mid-range hours, so that 8 fixes fit into the budget. Each point is the median of 300 lists.

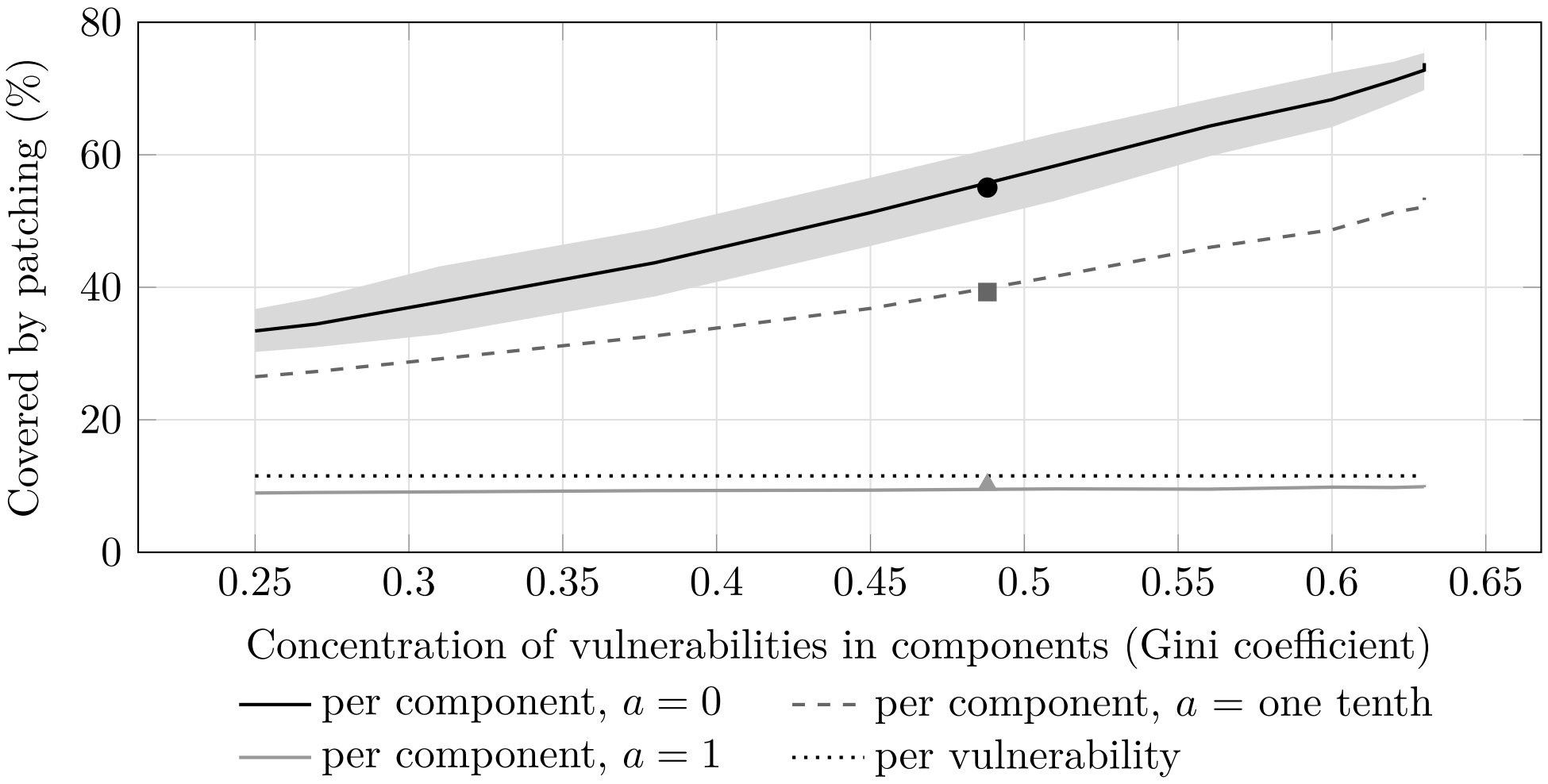
\begin{figure}[t]
\centering
\begin{tikzpicture}
\begin{axis}[width=0.8\textwidth,height=6cm,xlabel={Concentration of vulnerabilities in components (Gini coefficient)},ylabel={Covered by patching (\%)},
  ymin=0,ymax=80,label style={font=\small},tick label style={font=\small},grid=major,grid style={black!12},
  legend columns=2,legend cell align=left,legend style={font=\small,draw=none,at={(0.5,-0.22)},anchor=north,/tikz/every even column/.append style={column sep=0.5cm}}]
\addplot[draw=none,name path=lo,forget plot] table[x=gini,y=c0lo]{concentration.dat}; \addplot[draw=none,name path=hi,forget plot] table[x=gini,y=c0hi]{concentration.dat};
\addplot[black!15,forget plot] fill between[of=lo and hi];
\addplot[black,thick] table[x=gini,y=c0]{concentration.dat}; \addlegendentry{per component, $a=0$}
\addplot[black!60,thick,dashed] table[x=gini,y=c01]{concentration.dat}; \addlegendentry{per component, $a$ = one tenth}
\addplot[black!40,thick] table[x=gini,y=c1]{concentration.dat}; \addlegendentry{per component, $a=1$}
\addplot[black,thick,dotted] table[x=gini,y=pv]{concentration.dat}; \addlegendentry{per vulnerability}
\addplot[only marks,mark=*,mark size=2.2pt,black,forget plot] table[x=gini,y=c0]{concentration_testbed.dat};
\addplot[only marks,mark=square*,mark size=2pt,black!60,forget plot] table[x=gini,y=c01]{concentration_testbed.dat};
\addplot[only marks,mark=triangle*,mark size=2.4pt,black!40,forget plot] table[x=gini,y=c1]{concentration_testbed.dat};
\end{axis}
\end{tikzpicture}
\caption{Coverage by patching alone at 40 hours and mid-range hours, in synthetic lists with the 129 priorities and 43 components of the main population, depending on the concentration of vulnerabilities in components. Medians of 300 lists; the shaded area is the range between the 5th and 95th percentiles at $a=0$. Markers: the testbed.}\label{fig:concentration}
\end{figure}

Per vulnerability, coverage is 12\% by construction, and at $a=1$ it hardly depends on concentration (9--10\%; Figure~\ref{fig:concentration}).
Per component at $a=0$, it rises from 33\% when vulnerabilities are spread almost evenly (Gini 0.25) to 74\% when they are concentrated (Gini 0.63). Even an even spread leaves a gap, because a component has 3 vulnerabilities on average.
Our testbed (Gini 0.49) lies on the synthetic curve: 55\% with its real priorities and 54\% with priorities shuffled. The result therefore does not come from large components that happen to be urgent.
The curve keeps the number of vulnerabilities, the number of components, the priorities and the budget of the testbed. Because these also set the size of the gap, the curve does not show that the same values hold elsewhere.

Published counts give a first point of comparison. Over all version-confirmed vulnerabilities, actionable or not, all 18 systems of the testbed, not only the 12 with confirmed actionable vulnerabilities, hold 2813 vulnerabilities in 548 vulnerable components, on average 5.1 per component (median 2).
\citet{zerouali2022npm} report 2.60 (median 2) for vulnerable direct npm dependencies of GitHub projects and 5.16 (median 3) for indirect ones, and 4195 security updates by Dependabot correspond to 4978 vulnerabilities~\citep{mohayeji2023dependabot}.
The testbed lies within the range reported for npm dependencies, while a Dependabot update closes little more than one vulnerability on average. The actionable vulnerabilities of the testbed lie in larger components: the 43 components that hold them carry 872 confirmed vulnerabilities.
The figures come from different ecosystems, data sources and units. They indicate an order of magnitude, not where other systems lie on the curve.

A team can obtain a first indication from its own list. The number of vulnerabilities per component and their concentration can be read from a scan without any model. In our testbed, 20 of the 43 components have more than one actionable vulnerability.

\subsection{Exact Solution Versus a Greedy Heuristic}\label{sec:unit-solver}
All results use exact optima, and a simple greedy procedure comes close to them.
The procedure repeatedly takes the affordable step with the highest gain in covered priority per hour, and a step may replace a cheaper action with a better one.
This follows the greedy algorithm that \citet{pisinger1995minimal} describes for the multiple-choice knapsack problem, of which our model is an instance. Where that algorithm stops at the first step that does not fit, our procedure skips such steps and continues.
Over the three units and budgets of 40, 80 and 160 hours, with deactivation allowed, the median loss relative to the optimum is at most 0.6\% of the covered priority, and the largest loss in any draw is 3.4\%. With a marginal effort above zero, the median loss stays at most 0.4\%, but single draws lose up to 10.9\%.
The choice of the solver matters far less here than the assumption about shared work.
\citet{uuganbayar2021optimisation} report that a different greedy method, which removes security controls one by one, often misses the optimum when controls act on several threats, so our observation should not be generalized.

\begin{answer}
\textbf{Answer to Q1.} What patching covers in 40 hours depends mainly on the marginal effort: from 59\% of the total priority at $a=0$ to 12\% at $a=1$.
The decline appears with every priority score and population that we tried, also without WebGoat or the applications that are vulnerable by design. Its size depends on how strongly vulnerabilities are concentrated in components.
\end{answer}

\section{Added Value of Disabling Features (Q2)}\label{sec:gate}

\subsection{Effect of the Cost Assumption}\label{sec:unit-disabling}
The assumption about shared work also affects the value of alternatives to patching, and we use disabling features as an example.
If deactivation is charged once per feature, it adds 1.3 percentage points at $a=0$, 4.4 at $a=0.1$ and 9.4 at $a=1$ (Figure~\ref{fig:curve}, right).
At $a=1$ the upgrade of a component with many vulnerabilities rarely fits into the budget, and when it fits it takes most of it. For XStream it takes 33--66 hours. Deactivation is then usually the only affordable action for such a component, which produces the right end of the curve.

These figures charge the marginal effort only to patching. Each additional vulnerability that a feature reaches may also add work to its deactivation, for example because each has to be assessed.
In that case deactivation adds at most 4.5 points (2.9 at $a=0.1$, 4.5 at $a=0.25$ and 3.9 at $a=1$). We cannot tell which assumption is closer to practice, so we report both.

One library shows how the unit works. The training application WebGoat contains XStream with 36 version-confirmed vulnerabilities; 11 of them are actionable and hold 10.2\% of the total priority.
Only one lesson, a training module of WebGoat, uses the library, and the policy allows this lesson to be disabled.
If patches are charged per vulnerability and deactivation once per feature (the mixed variant below), patching XStream takes 11 fixes, or 33--66 hours, while one deactivation of 1--3 hours removes 9.2\% of the total priority.
Charged per component, one upgrade of 3--6 hours closes all 36 vulnerabilities, the 11 actionable ones included, and disabling the lesson saves little while leaving part of the priority in place.

If deactivation is also charged per vulnerability, as in the source of the hours, it adds 3.1 points.
In relative terms this is 21.8\%, because patching alone covers so little; for the component unit at $a=0$ the relative figure is 2.2\%.
The relative figures differ by a factor of about 10, the percentage points by a factor of between 2 and 3.

If only the patches are charged per vulnerability and deactivation once per feature (the mixed variant), deactivation adds 9.0 points, or 63.4\% in relative terms.
Charging both actions in the same way is the more cautious comparison, and a model that mixes the two units favours deactivation.
Without the applications that are vulnerable by design, the mixed variant gives 1.2 points.

\subsection{Results Without the Vulnerable-by-Design Applications}\label{sec:gate-webgoat}
Without WebGoat, deactivation adds 0.9 instead of 9.4 points at $a=1$, and 0.0 instead of 1.3 at $a=0$.
Without all three applications that are vulnerable by design, it adds between 0.3 and 1.1 points over the whole range (Figure~\ref{fig:curve}, right).

Values of about one point should not be interpreted further. At $a=0$, such gains come from small changes of the plan close to the budget limit and depend on how well the upgrades happen to fit into it.
This may also explain why the benefit is larger without all three applications than without WebGoat alone.
At $a=0$ and 40 hours, the benefit is above zero in 89\% of the draws for all 129 vulnerabilities, but in only 39\% without WebGoat.
The benefit cannot be negative, because the optimal plan may always do without deactivation.

\subsection{Sensitivity}\label{sec:unit-sensitivity}

\begin{table}[t]
\centering\small
\caption{Benefit of deactivation in percentage points at 40 hours, by effectiveness $\eta$. Median [5th, 95th percentile] of 300 draws. In the last three columns deactivation is charged once per feature.}\label{tab:eta}
\begin{tabular}{@{}lllll@{}}
\toprule
$\eta$ & Per vulnerability & \shortstack[l]{Per component,\\$a=0$} & \shortstack[l]{Per component,\\$a=0.1$} & \shortstack[l]{Per component,\\$a=0.25$} \\
\midrule
0.5 & 0.4 [0.0, 0.8] & 0.0 [0.0, 0.4] & 0.3 [0.0, 2.7] & 3.3 [0.1, 5.0] \\
0.7 & 1.4 [0.7, 2.1] & 0.0 [0.0, 0.8] & 2.3 [0.0, 4.8] & 5.4 [2.0, 7.1] \\
0.9 & 3.1 [2.0, 4.2] & 1.3 [0.0, 2.7] & 4.4 [1.6, 6.8] & 7.6 [4.2, 9.2] \\
1.0 & 4.2 [2.9, 5.3] & 2.3 [0.8, 3.8] & 5.4 [2.7, 7.9] & 8.7 [5.3, 10.2] \\
\bottomrule
\end{tabular}
\end{table}

The benefit depends strongly on the assumed $\eta=0.9$ (Table~\ref{tab:eta}). With $\eta=0.7$ the median benefit per component is zero at $a=0$.
The benefit grows with $\eta$ and, for each value of $\eta$, with the marginal effort.

The hours of deactivation matter as well. For the component unit at $a=0$ and with every upgrade at 4.5 hours, the relative benefit is 9.5, 7.0, 5.3 and 5.3\% when deactivation takes one, two, three or four hours.
These values are higher than the median of the draws (2.2\%). At equal hours, 8 upgrades always leave 4 hours unused, whereas with different hours the optimal plan fills the budget almost completely, with a median of 0.3 unused hours.

\subsection{Policy}\label{sec:gate-policy}
By definition, deactivation can act only where the feature map covers a vulnerable component and the policy allows the feature to be disabled automatically.
Among the 129 vulnerabilities, 17 can be reached in this way, through 8 features.

The labels in the maps change the result. The rule for protective features (Section~\ref{sec:maps}) raised 19 features to a level that requires approval.
This lowered the benefit from 4.9 to 3.1 points per vulnerability and from 2.5 to 1.3 points per component. What patching alone covers does not depend on the rule.

\begin{answer}
\textbf{Answer to Q2.} The benefit of disabling features is 1.3 percentage points at $a=0$. With a marginal effort above zero it rises to 9.4 points if only patching bears that effort, and to at most 4.5 if deactivation bears it too.
This result is far less robust than the one for patching: it rests mainly on applications that are vulnerable by design, on the assumed effectiveness of deactivation and on the labels in our feature maps.
\end{answer}

\section{Discussion}\label{sec:discussion}
\subsection{Why Disabling Features Adds Little When Work Is Shared}\label{sec:discussion-why}
At $a=0$, deactivation adds little in our testbed, and the feature maps explain why: each of the 8 features that may be disabled affects vulnerabilities of a single component.
One upgrade of this component closes all of these vulnerabilities completely, while deactivation closes them at most to the extent $\eta$.
Deactivation is then a cheaper but weaker version of the upgrade and helps mainly when the budget no longer pays for another upgrade.

This changes when upgrades become expensive. A marginal effort above zero is one cause, provided that the same effort is not also charged to deactivation.
We did not measure three other cases: features that depend on several vulnerable components, upgrades that take much longer than the hours we assumed, and vulnerabilities without an upgrade in larger numbers than here.

\subsection{Implications for Models}\label{sec:discussion-models}
\subsubsection{State How the Cost of a Fix Grows}
A model should charge hours to the actions a team actually performs, such as an upgrade, a new image or a configuration change.
It should also allow one action to close several vulnerabilities and state how the hours grow with their number.
Cost per vulnerability is correct where each vulnerability needs its own work, for example for flaws in an organization's own code, and cost per component where additional vulnerabilities add almost nothing.
If the growth is not known, a model should report its result for several values, as in Figure~\ref{fig:curve}.
The same question arises for every alternative to patching: if patches are charged per vulnerability and deactivation once per feature, the comparison favours deactivation (Section~\ref{sec:unit-disabling}).

\subsubsection{Report the Base Together with the Gain}
A relative gain is hard to judge without the coverage that patching alone achieves, because the same absolute gain looks large on a low base and small on a high one.
We recommend reporting both the base and the gain in percentage points next to any relative figure.

\subsection{Implications for Teams}\label{sec:discussion-teams}
A list of vulnerabilities is not a list of tasks. Grouping it by the upgrade that closes the entries shows which entries one upgrade would close; in our testbed, the 8 components with the most priority hold 55\% of it.

Teams can measure the resulting savings by recording, for each upgrade, the hours spent and the number of vulnerabilities closed.
Even a rough estimate would narrow the range of our results considerably, because most of the change takes place between $a=0$ and $a=0.25$.

Checking the installed versions first avoids work on vulnerabilities that are not present: in our testbed the check refuted 72 of the 251 actionable matches.

Disabling a feature is most useful when patching is not possible. The NIST guide to patch management~\citep{souppaya2022nist} describes temporary mitigation for the time before a patch is available or when a patch has problems.
The guide notes that such mitigation may have to be rolled back later.
Our data do not test this case, because 122 of the 129 vulnerabilities have a fixed version listed for the same package in OSV (queried on 27 December 2026).
Where a fixed version exists and the marginal effort is small, our model gives little reason to prefer deactivation to an upgrade.
Failed upgrades and downtime, which the model leaves out, may still be such a reason.

Teams that automate deactivation should decide in advance which features must not be disabled without approval.
In our testbed the first version of the rules disabled logging in one system, that is, the function that would help to notice an attack.

\section{Threats to Validity}\label{sec:threats}
\subsection{Construct Validity}\label{sec:threats-construct}
The hours are estimates by the engineers of one organization, and we transfer them to other systems and assign deactivation to one of their classes (Section~\ref{sec:model-assumptions}).
To account for this, we vary the hours within the published ranges and vary the hours of deactivation separately.

The marginal effort is unknown, and we assume that it is linear and the same for every component. The main result is a range over this unknown value, not an estimate of what a team would achieve.
After the analyses above, we tried to estimate it from public open-source repositories.
Studies of Dependabot show that one security update may fix several vulnerabilities~\citep{mohayeji2023dependabot}. The time to merge its pull requests depends mostly on how familiar the project is with the bot~\citep{alfadel2021dependabot}, and developers distrust updates that may break their code~\citep{he2023dependabot}. For this reason we did not use time as a measure of work.
We drew a pilot sample of 200 merged Dependabot pull requests, each updating a single dependency in a Maven, npm, PyPI or Go project.
Of these, 3 closed two or more known vulnerabilities, and 2 changed code outside the dependency files; neither of the latter was among the 28 that closed a vulnerability.
Our first list of dependency files flagged 10 pull requests as changing code; we extended the list after inspecting them.
None of the 100 merged dependency-bot merge requests that we checked in GitLab's own public repository recorded time spent.
The work that may grow with the number of vulnerabilities, such as assessment, testing and review, leaves no trace that these data could measure, so we did not continue. This does not show that the marginal effort is zero.

Coverage by deactivation is measured by the share of entry points of the affected features that are closed. For a vulnerability in a shared component, such as the PHP interpreter in DVWA, disabling some features of the application counts as a partial closure.
The vulnerability may, however, be reachable in other ways, so this measure favours deactivation.

The factor $\eta=0.9$ is an assumption without an external source, and the benefit of deactivation depends on it strongly (Table~\ref{tab:eta}). The model also leaves out lost functionality, failed upgrades and downtime (Section~\ref{sec:model-limits}).

Coverage is measured with the score of our own pipeline, which is not a validated measure of risk.
In a separate blind audit, the author assessed 50 actionable matches sampled before the version check, so they do not come from the 129.
The author judged urgent action necessary for 23 of them, a rate not significantly higher than for matches just below the threshold (4 of 15; one-sided Fisher's exact test, $p=0.15$).
The main result holds with other weights (Table~\ref{tab:robust}), but the list of vulnerabilities was selected with this score.

A component is identified by its package name. For 7 of the 43 components, the SBOM contains several versions or packages under one name, so that one upgrade in the model may be several in practice. Coverage per component may consequently be too high.

The vulnerabilities themselves come from one matching pipeline, and scanners disagree widely. On Docker Hub images, only 2.7\% of the distinct vulnerabilities found by three scanners are reported by all three, and 66.8\% by only one~\citep{kapelinski2026dockerhub}. Another scanner would give a different list and possibly a different concentration.

\subsection{Internal Validity}\label{sec:threats-internal}
The feature maps, the criticality labels, the organization profiles and the code come from the same person. Section~\ref{sec:gate-policy} shows that the labels change the size of the results.

Most analyses are exploratory, and some were added after the main results were known (Section~\ref{sec:order}). This includes the marginal effort, which carries the main result.

We found a defect in the matching of component names after a first round of results, and an overly broad link in one feature map after a second review. Both were repaired and all results were recomputed. Tests now compare the names in the maps with those in the vulnerability data for all systems.

The share of closed entry points is replaced by the share of features when a map gives no entry points. This concerns 40 of the 844 confirmed vulnerabilities, actionable or not, in components covered by a map.

\subsection{External Validity}\label{sec:threats-external}
The testbed has 18 systems chosen on purpose, and only 12 of them contain confirmed actionable vulnerabilities. Among these, 3 are vulnerable by design and contain most of the vulnerabilities that deactivation can reach.
Without them the result for patching still holds, but little is left of the benefit of deactivation (Section~\ref{sec:gate-webgoat}).
How strongly the unit matters elsewhere depends on how many vulnerabilities share an upgrade (Section~\ref{sec:unit-concentration}), so our figures should not be transferred to other systems.

One budget serves 12 unrelated systems, which no single team would necessarily maintain together.

Upgrades may close several vulnerabilities less often elsewhere. In the pilot sample of Section~\ref{sec:threats-construct}, from actively maintained open-source projects, only 3 of the 28 updates that closed a vulnerability closed more than one. Where this is the rule, the choice of unit matters less (Section~\ref{sec:unit-concentration}).

Almost all vulnerabilities of the main population have a fixed version. The results do not apply to vulnerabilities without one.
For some operating system releases, OSV has no data, so the affected matches remain unresolved and are not part of the main population.

The model knows two responses, patching and disabling features. Organizations also reduce exposure with network controls such as firewalls, address translation and segmentation, and with generic tools such as endpoint detection~\citep{souppaya2022nist,ethembabaoglu2024unpatchables}.
The model represents neither these controls nor the security posture of an organization as a whole.
Such a control can lower the risk of many vulnerabilities at once, for example of all vulnerabilities in a service that cannot be reached from outside, and it may compete for the same hours.
Our score has no signal of network exposure. It reflects exposure only through code reachability. A budget in our model therefore covers the priority as it stands before such controls.
Disabling features (Q2) is one mitigation of this kind. Whether other controls change our conclusions has not been tested.

\subsection{Conclusion Validity}\label{sec:threats-conclusion}
Part of the main result is arithmetic: 43 upgrades are fewer than 129 patches. What comes from the data is the concentration of vulnerabilities and priority, which determines the size of the effect (Section~\ref{sec:unit-patching}).

The intervals describe the uncertainty of the hours only. They do not describe how the results would vary over other systems, and we make no statistical inference to a population of systems.
Hours are drawn independently for each action; if the hours of different upgrades were correlated, the intervals would be wider.
The benefit of deactivation cannot be negative by construction, so an interval that starts at zero is not a test of whether a benefit exists. It shows that in some draws the optimal plan does not use deactivation.

\section{Conclusion}\label{sec:conclusion}
What a patching budget achieves on paper depends on an assumption that is easily left unstated: how much work an additional vulnerability adds when one upgrade closes several.
In our testbed this assumption moves the result more than the option of disabling features and far more than the choice of the optimization method.
Charging every vulnerability in full and charging only the upgrade are the two ends of one scale, and small steps away from the second end already matter.

Model builders should state this assumption and show the result for more than one value.
Users of such models should ask what one fix means before acting on a recommendation, and record the time of upgrades together with the number of vulnerabilities they close. Such records would replace our range with an estimate; without them, our result says how much is at stake, not which value is right.

Disabling features remains a reasonable option where an upgrade does not exist or cannot be deployed. Whether it pays off there has to be studied with systems that contain such cases, with measured hours, and with feature maps written by the people who operate the systems.

\section*{Data Availability}
The vulnerability snapshot of 3 July 2026, with the input signals and the result of the version check for every match, is archived with the companion study~\citep{zieba2026topologydata},
together with the public SBOM documents.

For this paper we deposited the result files from which every figure in the text is taken and the feature maps.
The deposit also contains the pull requests of the pilot sample in Section~\ref{sec:threats-construct} and the reference implementation of the scoring~\citep{zieba2026conddata,zieba2026condcode}.
For two of the systems, the SBOMs and the original feature maps are not public. Their feature maps are deposited in pseudonymized form, with neutral identifiers for features and entry points; on every vulnerability, the feature gate gives the same result with them as with the originals.

\section*{Declaration of Generative AI and AI-Assisted Technologies}
During the preparation of this work the author used Claude (Anthropic), via the Claude Code CLI, for editorial assistance with the manuscript (assembling, rephrasing and language), to support the literature search, and to help implement the analysis scripts.
Literature identified with AI assistance was verified against primary sources before citation, and every number from our analysis is generated by a script from result files that are part of the deposit.
The author reviewed and edited the content and takes full responsibility for the publication.

\bibliographystyle{elsarticle-harv}
\bibliography{refs}
\end{document}